\documentclass[trackchanges]{aastex701}
\usepackage{xcolor}
\usepackage{amsmath}
\usepackage{hyperref}

\begin{document}

\title{Cosmic Magnetogenesis from Population III.1 Flash Induction}

\author[orcid=0000-0001-5386-1400,sname='McDermott']{Jorie McDermott}
\affiliation{Dept. of Astronomy and Virginia Institute of Theoretical Astronomy, University of Virginia, Charlottesville, VA 22904, USA}
\email[show]{kvz7pu@virginia.edu}  
\author[orcid=0000-0002-3389-9142,sname='Tan']{Jonathan C. Tan}
\affiliation{Dept. of Astronomy and Virginia Institute of Theoretical Astronomy, University of Virginia, Charlottesville, VA 22904, USA}
\affiliation{Dept. of Physics \& Astronomy, Chalmers University of Technology, Gothenburg, Sweden}
\affiliation{Dept. of Astronomy \& Astrophysics, UC San Diego, San Diego, CA 92093, USA}
\email{jct6e@virginia.edu}

\begin{abstract}
The origin of large scale cosmic and galactic magnetic fields remains a major open question. The Population (Pop) III.1 model for supermassive black hole (SMBH) seeding predicts that progenitor supermassive stars flash ionized the universe at redshifts of $z\sim20$ via a burst of overlapping R-type HII regions of typical size $\sim1\:$cMpc. We evaluate the implications of this model for the generation of cosmic magnetic ($B-$) fields that would permeate the intergalactic medium (IGM) and early galactic halos. In a process we term ``Flash Induction'', electrons are separated from their progenitor baryonic structures, both on the global HII region scale and in overdense clumps in advance of the main ionization front. While the directly induced $B-$fields from this process are relatively weak, up to $\sim10^{-24}\:$G on scales of $\sim1\:$cMpc, we argue that final growth of magnetic fields during the $\sim100\:$Myr duration of the Pop~III.1 era reaches $\sim 10^{-20}\:$G on scales of $\sim1\:$cMpc. We discuss the implications of these results for the seed magnetic fields of early galaxies and the magnetization of the local intergalactic medium.

\end{abstract}

\keywords{Population III stars --- Cosmology --- Early universe --- Reionization --- Magnetic fields}



\section{Introduction}
\label{sec:intro}

Magnetic ($B-$) fields permeate the universe from 
planetary 
to intergalactic scales
and play important roles in many astrophysical processes. In particular, they may regulate the rate, clustering and mass-scales of star formation \citep[e.g.,][]{1989ApJ...345..782M,2009MNRAS.399L..94K,2012ARA&A..50...29C,2024ApJ...967..157L}.
However, the development of interstellar medium (ISM) $B-$fields, observed in the Milky Way diffuse ISM with strengths of several $\rm \mu G$, requires generation of an initial seed $B-$field in the early Galactic environment or else a ``primordial'' $B-$field inherited from the early universe, followed by subsequent dynamo amplification \citep[e.g.,][]{1997ApJ...480..481K}.

Some of the most stringent constraints on initial galactic seed $B-$fields, including potential primordial $B-$fields, come from observations of TeV blazars. 
For example, \citet[][]{Aharonian_2023} use Fermi-LAT gamma-ray and imaging air Cherenkov HESS  observations of such blazars that place upper limits on the presence of a GeV halo of inverse Compton up-scattered CMB photons from electron-positron pairs generated by primary gamma-ray - optical/infrared extragalactic background light photons
to place constraints on the intergalactic medium (IGM) $B-$fields of the local universe. 
For coherence lengths of $\sim1\:$Mpc, 
$B_{\rm IGM} > 7.1 \times 10^{-16}\:$G for assumed blazar duty cycles of 10 years. Adopting duty cycles of $10^4$ or $10^7\:$yr would raise this constraint to $> 1.8 \times 10^{-14}\:$G and $> 3.9 \times 10^{-14}\:$G, respectively.
Using similar methods, \citet{Burmeister_2026} report $B > 2.5 \times 10^{-17}\:$G with coherence length larger than 1~Mpc with $95\%$ confidence.
On the other hand, the non-detection of an IGM component of Faraday rotation from extragalactic sources places upper limits on IGM $B-$fields of $\sim10^{-9}\:$G \citep{2016PhRvL.116s1302P}. 

The origin of the IGM $B$-field is currently uncertain. One possibility is that it is primordial. However, such $B-$fields, present before cosmic recombination, induce small-scale baryonic density fluctuations that then impact the evolution of the ionization fraction during recombination, which then affects the CMB. Observations of CMB anisotropies thus constrain the strength of primordial $B-$fields, with latest estimates being $B_{\rm IGM,prim}(z=0)\lesssim 10^{-11}\:$G \citep{2019PhRvL.123b1301J}.
It has also been noted that such primordial $B-$fields, again via their impact on density fluctuations and recombination history, can help resolve aspects of the Hubble tension \citep{Jedamzik_2020}. Nevertheless, physical mechanisms for the ultimate origin of such primordial $B-$fields and their predicted strength remain uncertain.

Astrophysical processes could also seed galactic and IGM $B-$fields.
The Biermann battery process involves non-parallel gradients in electron density and pressure leading to generation of solenoidal electric fields and thence $B-$fields \citep{Biermann_1950}. Such conditions are expected to arise naturally due to the presence of oblique shocks during cosmological structure formation \citep[e.g.,][]{1989ApJ...342..650P,1997ApJ...480..481K,2008ApJ...688L..57X,2020MNRAS.496.5528M}, with estimated field strengths of $\sim 10^{-16}$ to $10^{-21}\:$G in the localized regions of individual dark matter minihalos to larger proto-galaxies. On larger scales and at redshifts $\sim 10$ to 100, weaker $B-$fields of $\sim10^{-24.5}\:$G are expected due to misaligned gas density and CMB temperature gradients \citep{2013PhRvL.111e1303N}.

Once seed $B-$fields are present in collapsed objects, it is expected that they can grow rapidly to near equipartition strengths via dynamo amplification. This process has been considered in first (Pop III) star minihalos \citep[e.g.,][]{2004ApJ...603..401T,2020MNRAS.496.5528M} and larger proto-galactic structures \citep[e.g.,][]{1997ApJ...480..481K}. It is then likely that these sources could pollute a portion of the IGM with their $B-$fields via magnetized outflows driven by supernova explosions or AGN jets \citep[e.g.,][]{2026arXiv260708812R}. However, the simulations of this process need to invoke uncertain sub-grid models for SMBH seeding, star formation and feedback, so it remains unclear if they can generate the large-scale IGM $B-$fields required by the gamma-ray observations of blazars.

The misaligned electron density and pressure gradients needed for the Biermann battery could also arise in ionization fronts and a number of authors have considered these structures as promising locations in which to seed cosmic $B-$fields \citep[e.g.,][]{1994MNRAS.271L..15S,Gnedin_2000}. For example, in the study of \citet{Gnedin_2000} $B-$field strengths of $\sim10^{-19}\:$G, highly ordered on $\sim$Mpc scales, were generated in a simulation of cosmic reionization at redshifts $z\sim 5-7$. However, such a field strength appears to be too small to account for the blazar observations.

Plasma instabilities, such as the Weibel instability, could also give rise to $B-$fields in ionization fronts and shocks. This mechanism has been considered as an alternative to the Biermann battery with the capability to generate rapidly growing magnetic fields of a large magnitude \citep[e.g.,][]{Schlickeiser_2003,zhou_2024,mcdermott_2026}. For example, \cite{Schlickeiser_2003} find a maximum cosmological magnetic field generated by shocks of order $\sim 10^{-7}$ G. However, these calculations can vary widely depending on how the instability is created and scale being considered. This is demonstrated in \cite{mcdermott_2026} where the linear growth of the instability, and by extension the magnetic field, is examined for a reionization front over a range of length scales.

Here we propose an alternative mechanism of cosmic magnetogenesis based on a process of ``Flash Induction'' of $B-$fields in R-type ionization fronts, which, to the best of our knowledge, has not previously been discussed in the research literature. Furthermore, we carry out the calculation of this process for the particular case of the Population (Pop) III.1 flash ionization scenario proposed by \citet{2025ApJ...989L..47T}, which involves an early, transient phase of ionization at $z\sim20$ via overlapping R-type HII regions driven by supermassive Pop III.1 stars that are progenitors of the cosmic SMBH population \citep[see also][]{2019MNRAS.483.3592B,Tan_2024,2025MNRAS.542.1532S,2026ApJ..1005L..32T,2026arXiv260528777P,2026arXiv260619459A,2026arXiv260924989U,2026arXiv261012552W,2026arXiv261116005B,2026arXiv261116006K}.



\section{Magnetogenesis via Pop III.1 Flash Induction}
\label{sec:mech}

\subsection{Pop III.1 R-type Ionization Fronts}

Following the Pop III.1 flash ionization scenario of \citet{2025ApJ...989L..47T}, we consider a supermassive, i.e., $\sim10^5\:M_\odot$, metal-free star at redshift $z_{\rm flash}\sim20$, who's growth to this scale has been enabled by weakly interacting massive particle (WIMP) dark matter annihilation support, but is now near its zero age main sequence (ZAMS) structure. Such a star is expected to have a luminosity near that of the Eddington luminosity, a photospheric temperature near $\sim10^5\:$K, and thus emit $S\sim10^{53}$ H-ionizing ($>13.6\:$eV) photons per second, enough to ionize a large volume of the IGM. 
With stellar lifetimes generally expected to be $\lesssim10\:$Myr and given the low cosmic mean density of the IGM, i.e., number density of H nuclei of $n_{\rm H}=1.78\times10^{-3}\:{\rm cm}^{-3} (1+z_{\rm flash})_{21}^{3}$ (where $(1+z_{\rm flash})_{21}\equiv (1+z_{\rm flash})/21$), there is insufficient time to establish ionization equilibrium, i.e., of a Str\"omgren sphere, and instead the entire evolution is described by that of an expanding ``R-type'' HII region. For a fiducial stellar lifetimes and ionizing luminosities the maximum extent of the R-type HII region is \citep{Tan_2024}
\begin{equation}
\label{eq:Rmax}
    R_{\rm HII,max} = 1.10 t_{*,10}^{1/3} S_{53}^{1/3} \:{\rm cMpc} = 52 t_{*,10}^{1/3} S_{53}^{1/3} (1+z_{\rm flash})_{21}^{-1} \:{\rm kpc},
\end{equation}
where $t_{*,10}\equiv t_*/10\:{\rm Myr}$ and  $S_{53}\equiv S/10^{53}\:{\rm s}^{-1}$.
In the Pop III.1 scenario for SMBH seeding the universe is filled with these R-type HII regions, which thus sets the abundance of SMBHs to be $n_{\rm SMBH}\sim 0.1\:{\rm cMpc}^{-3}$ \citep{Tan_2024,2026arXiv260528777P}.

The speed of expansion of the R-type HII region is given by:
\begin{equation}
v_{\rm HII} \simeq \frac{S}{4\pi R^2 n_{\rm H}} = 1,870 \frac{S_{53}}{R_{\rm HII,50}^{2} (1+z_{\rm flash})_{21}^3}\:{\rm km\:s}^{-1},
\end{equation}
where $R_{\rm HII,50}\equiv R_{\rm HII}/50\:$kpc. Thus the speed is very rapid during the beginning of the evolution, but then slows as the ionization (I-)front approaches its maximum extent. 

Photons from the Pop III.1 star propagate radially outward and ionize H if their energies are $>13.6\:$eV (and He if energies are $>24.6\:$eV for singly-ionized; $>54.4\:$eV for doubly-ionized) to produce free electrons. These electrons are ejected with kinetic energies, $E_{\rm ke}$, that are typically at least a few eV, but can be $\sim 10\:$eV for photons with $\sim24\:$eV, i.e., just below the energy for singly-ionized He, and $\sim40\:$eV for photons with $\sim54\:$eV, just below the second ionization potential of He. As we discuss below, the process of Flash Induction is expected to be dominated by the more extreme tail of higher energy photons and we will consider $100\:$eV as a fiducial value, i.e., $E_{\rm ke,100}=1$.

The velocity of the photo-ionized electrons, 
set by their excess kinetic energy after photoionization,
is given by
\begin{equation}
    v_e = 
    \sqrt{\frac{2 E_{\rm ke}}{m_e}} = 5,930 E_{\rm ke,100}^{1/2} \:{\rm km\:s^{-1}}.
\label{eq:v_e}
\end{equation}
However, note that these velocities tend to be transverse with respect to the photon trajectory, with transverse momentum balanced by proton recoil.
The net radial drift speed of the electrons is given by the momentum of the photons and is evaluated as
\begin{equation}
    v_{e,r} = \frac{h\nu}{m_e c} = 58.5 E_{100} \:{\rm km\:s^{-1}}.
\label{eq:v_er}
\end{equation}
The systematic photoionization drift of these electrons is then expected to establish an electric potential of
\begin{equation}
    \Phi_{\rm p.i.} = \frac{m_e v_{e,r}^2}{2e} = 3.25\times10^{-5} E_{100}^2\:{\rm statvolt}.
\end{equation}


Note that the ionization front, as defined by the zone where the ionization fraction transitions from mainly neutral to fully ionized, is expected to be relatively thin, as long as most H-ionizing photons have energies that are modest compared to 13.6~eV. For example, if the stellar photospheric temperature is $10^5\:$K, then the peak of the spectrum corresponds to a photon energy of $\sim43\:$eV. The mean free path (mfp) of photons due to the photoionization of H in fully neutral gas is given by
\begin{equation}
    \lambda_{\rm p.i.} = \frac{1}{n_{\rm H}\sigma_{\rm p.i.}} \simeq 29.0 (1+z_{\rm flash})_{21}^{-3} \left(\frac{h\nu}{13.6\:{\rm eV}}\right)^3\:{\rm pc}.
\end{equation}
Thus, at 43~eV, the mfp rises to about 1~kpc, which is still small compared to the global extent of the HII region. However, by energies of 100~eV, we have $\lambda_{\rm p.i.} = 11.5\:$kpc. Note that for energies $>24.6\:$eV, including the effects of photoionization of He reduces the mfp by about a factor of two \citep[e.g.,][]{Draine+2010+162+181}. We approximate this via:
\begin{equation}
\label{eq:mfp_pi}
    \lambda_{\rm p.i.} \simeq 6 (1+z_{\rm flash})_{21}^{-3} \left(\frac{h\nu}{100\:{\rm eV}}\right)^3\:{\rm kpc}.
\end{equation}

We next consider the fate of the photoionized electrons. These particles exchange momentum via long range interactions with other charges in the local plasma and so can have their bulk motions terminated after a deflection time given by 
\begin{eqnarray}
    t_{\text{defl}} & = & \frac{m_e^2 v^3}{8 \pi n_e e^4 \ln(\Lambda)}\nonumber\\ & = & 9.2\times10^5  \frac{E_{\rm ke,100}^{3/2}}{f_{i,-4} \ln(\Lambda)_{25}} (1+z_{\rm flash})_{21}^{-3}\: {\rm yr},
\end{eqnarray}
where $\Lambda$ is the ratio of the Debye screening length to the strong scattering scale $\sim e^2/E_{\rm ke}$ with $\ln(\Lambda)_{25}\equiv\ln(\Lambda)/25$ and $\ln(\Lambda)\simeq 25$ for IGM conditions \citep{Draine+2010+162+181}. The ionization fraction in the IGM ahead of the ionization front is $f_i\sim10^{-4}$ due to residual free electrons left over from recombination, so that $n_e\simeq f_i n_{\rm H}$. Thus we evaluate a typical deflection scale as
\begin{equation}
    \lambda_{\rm defl} = v_e t_{\rm defl} = 5.60 \frac{E_{\rm ke,100}^{2}}{f_{i,-4} \ln(\Lambda)_{25}} (1+z_{\rm flash})_{21}^{-3} \:{\rm kpc}.
\end{equation}
We see that for $E_{\rm ke}\sim 100\:$eV the deflection length is similar to the photoionization mfp. However, if these electrons are produced inside the near fully ionized zone of the HII region, their deflection length scale would be $\lesssim 10\:$pc.

Next consider the cross section for the photoionized electrons to collisionally ionize H atoms. In the limit $E_{\rm ke}\gg 13.6\:$eV , this cross section is $\sigma_{\rm c.i.}\simeq \pi a_0^2 = 8.8\times10^{-17}\:{\rm cm}^2$ \citep{Draine+2010+162+181},
so the mfp of this process is 
\begin{equation}
\label{eq:mfp_ci}
\lambda_{\rm c.i.} = 2.07 (1+z_{\rm flash})_{21}^{-3}\:{\rm pc}.
\end{equation}
Therefore we expect that the stopping of fast electrons in the mainly neutral IGM ahead of the I-front will be controlled by this process. However, we note that these secondary electrons will still carry the momentum of the primary electrons and contribute to the overall current density, discussed below. From these considerations we see that radial extent of the zone where flash ionization currents are produced is set by $\lambda_{\rm p.i.}$

Radiation pressure from the Pop III.1 star will give a net radial force on the electrons. We evaluate this as
\begin{eqnarray}
    F_{\rm rad} & = & \frac{f_L L_{\rm bol,III.1}}{4\pi R_{\rm HII}^2} \frac{\sigma_T}{c}\\
    & =& f_L \frac{G m_p M_{\rm III.1}}{R_{\rm HII}^2},
\end{eqnarray}
where $f_L$ is the fraction of the bolometric luminosity of the star that reaches a given radial location, $R_{\rm HII}$, and we have assumed the star has a luminosity equal to Eddington. 
Balancing this force with that due to an electric potential of the HII region yields
\begin{equation}
    \Phi_{\rm rad} = \frac{Q_{\rm HII}}{R_{\rm HII}} = 1.5\times10^{-6} M_{\rm III.1,5} R_{\rm HII,10}^{-1}\:{\rm statvolt},
\end{equation}
where $M_{\rm III.1,5}\equiv M_{\rm III.1}/10^5\:M_\odot$.

\subsection{The global HII region induced \texorpdfstring{$B-$}{B-}field}

Thus we see that during the expansion of an R-type HII region driven by a supermassive Pop III.1 star there is a global radial current and induced electric potential that is generated during the photoionization process, including subsequent enhancement by radiation pressure. The total amount of charge involved in the establishment of this potential is given by
\begin{equation}
       N_{e,J,{\rm HII}} = \frac{\Phi_{\rm HII} R_{\rm HII}}{e} = 3.2\times10^{28} \Phi_{\rm HII,-4} R_{\rm HII,50},
\end{equation}
where $\Phi_{\rm HII,-4}\equiv \Phi_{\rm HII}/10^{-4}\:{\rm statvolt}$. We note that this is a very small number of electrons compared to the total photoionization budget. For example, if we treat the stellar spectrum as a blackbody with a temperature of $10^5\:$K, then for energies $>100\:$eV there would be $\sim3 \times 10^{68}$ photons emitted over a 10~Myr lifetime. Thus, even allowing for softer radiation fields that are expected from more realistic stellar atmosphere models, if Pop III.1 photospheres are near $10^5\:$K the photon production budgets will be many orders of magnitude greater than needed to establish the above currents.

Under these assumptions, this means that current flows and establishment of electric potentials of $\sim 10^{-4}$ statvolt should occur very early during the evolution of the star and HII region. However, more realistically, in models of Pop III.1 protostellar evolution \citep{2025arXiv250700870N,2025arXiv251000216T} the photospheric temperature is expected to rise gradually from $\sim 6,000\:$K to $\sim10^5\:$K on timescales related to the decay time of dark matter annihilation support of the star. Below, we will consider the two limiting cases; one of a near instantaneous current and one that grows more gradually.

\begin{figure*}[ht]
    \centering
    \includegraphics[width=1.0\linewidth]{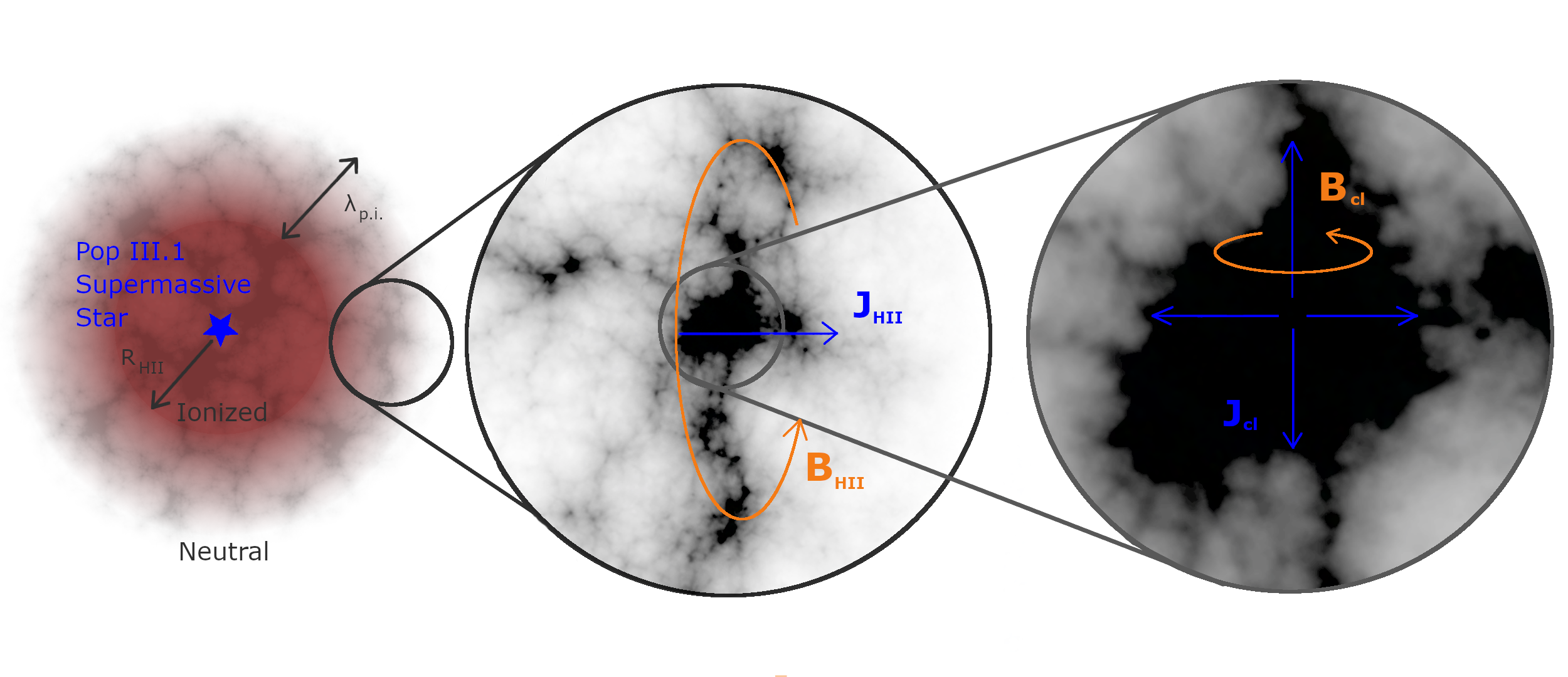}
    \caption{Overview of cosmic magnetogenesis via Pop III.1 Flash Induction. {\it (a) Left:} Global R-type HII region and ionization front around a single Pop III.1 supermassive star. The I-front sweeps over modest density fluctuations present in the IGM at $z\sim20$. The relevant length scales, labeled in the image, are the radius of the HII region, $R_{\text{HII}}\sim50\:$kpc ($1\:{\rm cMpc}$ at $z\sim20$) and the mean free path of high energy ($\sim100\:$eV) photons, $\lambda_{\text{p.i.}}\sim10\:$kpc. {\it (b) Middle:} The image zooms in on an example overdensity to show the local enhanced radial current density driven by the HII region ($J_{\rm HII}$) and induced magnetic field ($B$). {\it (c) Right:} The image shows a further zoom on the central dense clump of panel (b). Radial diffusion of photo-ejected electrons leading to a current density $J_{\rm cl}$ is indicated with the blue arrows and an example associated magnetic field, $B_{\rm cl}$. Pop III.1 flash ionization is expected to lead to generation of electric potentials around all dense structures up to $\sim1\:$statvolt.}
    \label{fig:mag_field_cartoon}
\end{figure*}

In terms of spatial structure, as shown in Figure~\ref{fig:mag_field_cartoon}a and b, 
we assume the photoionized electrons are located in a shell of radius $R_{\rm HII}$ and thickness 
$\sim \lambda_{\rm p.i.}$, 
which we normalize to 10~kpc, i.e., defining $\lambda_{\rm p.i.,10}\equiv \lambda_{\rm p.i.}/10\:{\rm kpc}$. 
The number density of ejected electrons flowing in a current to establish this electric potential is
\begin{equation}
    n_{e,J,{\rm HII}}  \sim  \frac{N_{e,{\rm HII}}}{4\pi R_{\rm HII}^2\lambda_{\rm p.i.}}  
    =  3.5 \times10^{-42} \frac{V_{\rm HII,-4}}{R_{\rm cl,50}^2 \lambda_{\rm p.i.,10}} \:{\rm cm}^{-3}.
\end{equation}
The current density is given by
\begin{equation}
    J = n_{e,J} e v_e.
\end{equation}
Consider a clump substructure with radius $R_{\rm cl}\sim\lambda_{\rm p.i.}$ within the shell with $\sim30\%$ overdensity compared to the IGM mean ($f_{\Delta\rho,0.3}\equiv f_{\Delta\rho}/0.3$), which is the average value expected on scales $\sim0.2\:$cMpc at $z=20$.
When the I-front sweeps over the clump, there will be a net excess current at this location corresponding to
\begin{equation}
    I \sim f_{\Delta \rho} \pi R_{\rm cl}^2 n_{e,J} e v_e
\end{equation}
and an induced magnetic field at the clump surface
\begin{eqnarray}
    B_{\rm flash,HII} & = & \frac{2}{c}\frac{I}{R_{\rm cl}}\\
    & = & \frac{2\pi f_{\Delta\rho}}{c} R_{\rm cl} n_{e,J} e v_e\\
    & = & 3.3\times10^{-32} f_{\Delta\rho,0.3} \frac{R_{\rm cl,10} \Phi_{\rm HII,-4} v_{e,r,100}} {R_{\rm HII,50}^2 \lambda_{\rm p.i.,10}}  {\rm G},
\end{eqnarray}
 where $v_{e,r,100}\equiv v_{e,r}/100\:{\rm km\:s}^{-1}$. We see that this induced $B-$field due to the global radial current is very small.

\subsection{Local clump-scale induced \texorpdfstring{$B-$}{B-}fields}

In addition to the global radial current and potential, we expect creation of net transverse currents arising from density inhomogeneities, where the high photoelectron velocities (Eq.~\ref{eq:v_e}) lead to a net diffusion of charge out of overdense regions (see Fig.~\ref{fig:mag_field_cartoon}c). For these, we again consider an idealized clump of radius $R_{\rm cl}$. These transverse currents lead to charge separation and the build up of an electric fields. We expect the Coulomb potential of a clump that has a net ejection of electrons
to reach a level similar to that of the photon energies for which there are sufficient fluxes of photons to maintain charge separation. For example, consider up to $\sim300\:$eV photons that produce electrons with similar kinetic energies. Then the Coulomb potential is expected to reach $\Phi_{\rm cl}\sim E_{\rm ke}/e \sim 300\:$V, i.e., about 1.0 statvolt. 
The net charge needed to establish this potential is
\begin{equation}
    N_{e,J,{\rm cl}} = \frac{\Phi_{\rm cl} R_{\rm cl}}{e} = 6.4\times10^{31} \Phi_{\rm cl,1} R_{\rm cl,10},
\end{equation}
where $\Phi_{\rm cl,1}\equiv\Phi_{\rm cl}/ 1\:{\rm statvolt}$. Thus the number density of photo-ejected electrons to establish this local current is
\begin{equation}
    n_{e,J,{\rm cl}}  \sim  \frac{3 N_{e,{\rm cl}}}{4\pi R_{\rm cl}^3}  
    =  5.2 \times10^{-37} \frac{\Phi_{\rm cl,1}}{R_{\rm cl,10}^2} \:{\rm cm}^{-3}.
\end{equation}
and the induced magnetic field at the clump surface is
\begin{eqnarray}
    B_{\rm flash,cl} & = & \frac{2}{c}\frac{I}{R_{\rm cl}}\\
    & = & \frac{2\pi}{c} R_{\rm cl} n_{e,J} e v_e\\
    & = & 1.6 \times 10^{-24} R_{\rm cl,10}^{-1} \Phi_{\rm cl,1} v_{\rm e,4} \:G
\end{eqnarray}
where $v_{e,4}\equiv v_{e}/10,000\:{\rm km\:s}^{-1}$. Thus we see that flash induced $B-$fields on clump scales are significantly stronger than the global HII region induced field, although still relatively weak. Once the main I-front sweeps over these regions, further amplification of the $B-$field may occur via the development of the Weibel instability \citep[e.g.,][]{mcdermott_2026}.




\subsection{Magnetic fields from cosmic flows of charged overdensities}

Given the above considerations, we expect photoelectrons will tend to be ejected from {\it all} dense structures ahead of the main I-front. And in the Pop III.1 scenario, this involves a large fraction of the volume of the universe, i.e., most cosmic overdense structures will be charged up to an electric potential $\Phi_{\rm cl}\sim 1\:{\rm statvolt}\sim 300\:$V. They will persist in this state for the global duration of the Pop III.1 phase, $\Delta t_{\rm III.1}\sim100\:$Myr, i.e., from $z\sim 30$ to $\sim20$.
During this phase gravity will be compressing and accelerating these baryonic structures. Baryonic streaming motions will also be occurring \citep{2010PhRvD..82h3520T} with speeds $v_{\rm stream}\sim 30\:{\rm km\:s}^{-1}$. We next consider the implication is all these cosmic flows are generating currents and associated magnetic fields.

To estimate the resulting magnetic field from this process, we consider Faraday’s law:
\begin{equation}
    \frac{d B}{d t} \sim \frac{c E}{L} \sim \frac{c \Phi}{L^2},
\end{equation}
where $E$ is the electric field of a structure of length scale $L$ that is charged to a potential $\Phi$. Thus we estimate that the overall Pop III.1 flash induction $B-$field reaches a strength of
\begin{eqnarray}
    B_{\rm flash,III.1} & \sim &  \frac{c \Phi \Delta t_{\rm III.1}}{L^2}\\
    & = & 1.0 \times 10^{-19} \Phi_1  \Delta t_{\rm III.1,100} L_{\rm 10}^{-2}\:G,\\
    & = & 4.0 \times 10^{-21} \Phi_1  \Delta t_{\rm III.1,100} L_{\rm cMpc}^{-2}\:G,
    \label{eq:faraday}
\end{eqnarray}
where $\Delta t_{\rm III.1,100}\equiv \Delta t/100\:$Myr, $L_{10}\equiv L/10\:$kpc and $L_{\rm cMpc}\equiv L/1\:$cMpc (for an end of the Pop III.1 era at $z\sim20$).

\subsection{Implications for high-redshift galaxies}

The $B-$fields implied by Eq.~(\ref{eq:faraday}) are expected to be present at the onset of most galactic halos. For dark matter mini-halos of mass $\sim 10^6\:M_\odot$ and typical scale $\sim0.1\:$kpc, the implied field strength is $B_{\rm minihalo}\sim 10^{-15}\:$G. This is significantly larger than the $\sim10^{-26}\:$G Biermann-seeded $B-$field that \citet{2004ApJ...603..401T} assumed in their model of protostellar disk dynamos around Pop III protostars. However, we note that \citet{2020MNRAS.496.5528M} has argued that a local turbulent dynamo in the minihalo would rapidly amplify magnetic fields to near equipartition values. Nevertheless the amount of amplification that is required would be significantly reduced if seed fields are generated by Pop III.1 Flash Induction. The general implications and impact of enhanced seed $B-$field strengths on first stars and early galaxies needs further exploration in detailed numerical simulations.



\subsection{Implications for the local IGM \texorpdfstring{$B-$}{B-}field}

Following the epoch of Pop III.1 flash ionization, the strength of the residual IGM $B-$field is then diluted by cosmic expansion so that the local, $z=0$ IGM $B-$field is given by
\begin{eqnarray}
B_{{\rm IGM},z=0} &= & \frac{B_{\rm flash}}{(1+z_{\rm flash})^2} = \frac{2.3 \times10^{-3}} {(1+z_{\rm flash})_{21}^{2}}B_{\rm flash}\\
 & \rightarrow & 2.3 \times 10^{-22} \Phi_1 \Delta t_{\rm III.1,100} (1+z_{\rm flash})_{21}^{-2}  L_{10,z=20}^{-2}\:{\rm G}\\
 & \rightarrow & 1.0 \times 10^{-23} \Phi_1 \Delta t_{\rm III.1,100} (1+z_{\rm flash})_{21}^{-2}  L_{\rm cMpc}^{-2}\:{\rm G}
\end{eqnarray}

We note that the above estimate is significantly weaker than the lower limit values of $\sim 10^{-14} - 10^{-17}\:$G \citep{Aharonian_2023,Burmeister_2026} needed to explain TeV blazar observations (see \S\ref{sec:intro}). Thus, further growth via amplification in I-front instabilities, dynamo amplification in IGM environments and/or pollution of these environments by outflowing galactic $B-$fields appears to be needed.




\section{Summary \& Discussion}

We have presented a mechanism for cosmic magnetogenesis based on ``Pop III.1 Flash Induction'' associated with R-type HII regions driven by supermassive Pop III.1 stars. The Pop III.1 model has been motivated to explain the existence of the observed SMBH population \citep{2019MNRAS.483.3592B}. A prediction of the model is that there is an early phase of flash ionization of the universe at $z\sim20$, which has more recently been invoked to explain various tensions facing $\Lambda$CDM, especially ``negative neutrino masses'' and ''dynamic dark energy'' \citep[e.g.,][]{2025PhRvD.112d3541J,2025ApJ...989L..47T,2026PhRvL.136h1002S,2026ApJ..1005L..32T}.

Here we have explored the implications of such a phase of flash ionization for the origins of interstellar and intergalactic magnetic fields. The directly induced $B-$fields on the global scale of the R-type HII regions due to photoionization momentum and radiation pressure are found to be very small, i.e., $B_{\rm flash,HII}\sim10^{-32}\:$G on scales $\sim 1\:$cMpc. The induced $B-$fields from diffusion of photoelectrons from overdense clumps are found to be stronger, i.e., $B_{\rm flash,cl}\sim 10^{-24}\:$G on scales of $\sim 10\:$kpc at $z=20$, i.e., ~$\sim0.2\:$cMpc. 

Building on these results, we conclude that a large fraction of cosmic ovserdense structures are likely to acquire electrostatic potentials of $\sim 1\:$statvolt$\:\sim 300\:$V due to trace high energy photoionization from Pop III.1 stars occurring in advance of the main R-type I-fronts. The motion of these structures due to cosmic structure formation during the Pop III.1 phase lasting $\sim 100\:$Myr is expected to generate $B-$fields $\sim 10^{-19}\:$G on scales of 10~kpc at $z\sim 20$. Such field strengths are somewhat stronger than generated by the more commonly adopted Biermann battery mechanism, especially on small scales relevant to first star and early galaxy formation. 

An extension of the flash induction model, to be investigated in future work, may be developed based on ionization by x-ray background photons from the early SMBH population from $z\sim20$ down to $z\sim6$. Such a model is expected to yield higher electric potentials for cosmic overdensities and a longer growth period of $\sim 1\:$Gyr. These effects may boost the induced $B-$field strengths by factos of $\sim100$. 

However, the observations of local IGM $B-$fields of $\gtrsim10^{-17}\:$G remain challenging to explain with the fiducial Pop III.1 Flash Induction model, unless their is significant further growth the field or the signal is dominated from structures on scales $\lesssim 1\:$ckpc.



\begin{acknowledgements} 
We thank Chris McKee and Bruce Draine for insightful discussions. J.M. and J.C.T. acknowledge support from the Virginia Institute for Theoretical Astrophysics (VITA), supported by the College and Graduate School of Arts and Sciences at the University of Virginia.
\end{acknowledgements}



\bibliography{main}{}
\bibliographystyle{aasjournalv7}



\end{document}